\documentclass[aip,jcp,reprint]{revtex4-2}

\usepackage[english]{babel}
\usepackage{amsmath, amssymb, mathtools, bm, physics}
\usepackage{braket}
\usepackage{ifthen}
\usepackage{graphicx,float}
\usepackage{multirow}
\usepackage[RGB,dvipsnames]{xcolor}
\definecolor{dodgerblue}{rgb}{0.12, 0.56, 1.0}
\definecolor{darkcyan32144140}{RGB}{32,144,140}
\definecolor{darkslateblue5294141}{RGB}{52,94,141}      
\definecolor{darkslateblue6467135}{RGB}{64,67,135}
\definecolor{darkslateblue7235116}{RGB}{72,35,116}      
\definecolor{darkslategray38}{RGB}{38,38,38}
\definecolor{greenyellow18922238}{RGB}{189,222,38}      
\definecolor{indigo68184}{RGB}{68,1,84}                 
\definecolor{lavender234234242}{RGB}{234,234,242}
\definecolor{mediumseagreen34167132}{RGB}{34,167,132}   
\definecolor{mediumseagreen68190112}{RGB}{68,190,112}
\definecolor{teal41120142}{RGB}{41,120,142}
\definecolor{yellowgreen12120981}{RGB}{121,209,81}
\colorlet{bluedarkslateblue5294141}{blue!50!darkslateblue5294141}
\newcommand{\eprswtd}{\sigma_\text{WT-S}}
\newcommand{\eprSM}{\sigma_\text{WT-T}}
\newcommand{\eprME}{\sigma_\text{WT-E}}
\newcommand{\eprcgME}{\sigma_\text{WT-cE}^\text{(ii)}}
\newcommand{\eprcgMEe}{\sigma_\text{WT-cE}^\text{(i)}}
\newcommand{\eprstrobpsi}{\sigma_\text{aWT}}
\newcommand{\eprstrobpsicg}{\sigma_\text{caWT}}
\newcommand{\eprcgpk}{\sigma_\text{cTR}}
\newcommand{\eprpk}{\sigma_\text{TR}}
\newcommand{\eprU}{\sigma_\text{P}}
\newcommand{\eprcgU}{\sigma_\text{cP}}
\newcommand{\eprTUR}{\sigma_\text{TUR}}
\newcommand{\eprcgMEhelper}[1]{\sigma_{\text{cg}#1}}
\newcommand{\eprMEhelper}[1]{\sigma_{\text{ME}#1}}
\newcommand{\link}[1]{#1_\pm}
\newcommand{\mean}[1]{\left\langle #1\right\rangle}

\newcommand{\mei}{\mathcal{I}}
\newcommand{\mej}{\mathcal{J}}
\newcommand{\pssi}{p_i^\text{s}}
\newcommand{\pssj}{p_j^\text{s}}
\newcommand{\pss}[1]{p_{#1}^\text{s}}
\newcommand{\Labss}{\bm{L}_\text{abs-S}}
\newcommand{\Labst}{\bm{L}_\text{abs-T}}
\newcommand{\wtdpsi}[3]{\psi_{#1\to #2}(#3)}

\newcommand{\wtdpsiobs}[3]{\Psi_{#1\to #2}(#3)}
\newcommand{\wtdPsi}[3]{X_{#1\to #2}(#3)}
\newcommand{\wtdPsiAmp}[3]{x_{#1\to #2}(#3)}
\newcommand{\wtdnu}[3]{\nu_{#1\to #2}(#3)}

\newcommand{\pweight}[1]{\mathcal{P}\left[#1\right]}
\newcommand{\pathw}[1]{\mathcal{P}[#1]}

\newcommand{\fpt}[3]{\phi_{#1\to #2}(#3)}
\newcommand{\propagator}[3]{U_{#1\to #2}(#3)}

\newcommand{\snippetO}[3]{\Upsilon_{#1\to #2}(#3)}
\newcommand{\snippeto}[3]{\Gamma_{#1\to #2}(#3)}

\newcommand{\snippet}[3]{\gamma_{#1\to #2}(#3)}

\newcommand{\obsO}{\mathcal{O}}
\newcommand{\obsOs}{\mathcal{O}^\text{s}}
\newcommand{\condp}[2]{p_{#1\vert #2}}

\DeclareMathOperator{\Var}{Var}

\newcommand{\transpose}{\intercal}

\newcommand{\REFSspeedlimits}{ito17,shir18,ito20,vo20,fala20a,yosh21,naga25}
\newcommand{\REFSeprothers}{vanv20,naka21,dech21,neri23,dite24,igos25a,chen26,raux26,seif25a}
\newcommand{\REFStur}{bara15,ging16,hyeo17,hwan18}
\newcommand{\REFSturgen}{piet17,dech18,horo20,koyu20,mani20,otsu20,dieb23,vanv23,piet24,asly25,busc26}
\newcommand{\REFSwtdestimators}{mart19,skin21a,ehri21,vdm22,haru22,vdm22b,blom24a,maie24,haru24b,kapu22,erte24,degu24,degu24a,ghos26}
\newcounter{mscenario}
\newcommand{\scenarioNew}{\refstepcounter{mscenario}\themscenario \label{scen:\themscenario}}
\newcommand{\scenarioSection}[1]{\refstepcounter{mscenario}\subsubsection*[Scenario \themscenario ---#1]{Scenario \themscenario\label{scen:\themscenario}---#1}}
\usepackage{hyperref}
\usepackage[nameinlink]{cleveref}
\Crefname{equation}{Eq.}{Eqs.}
\Crefname{figure}{Fig.}{Figs.}
\usepackage{enumitem}
\usepackage{tikz}
\usetikzlibrary{external,cd}
\tikzsetexternalprefix{tikz/}
\usepackage{pgfplots}
\usepgfplotslibrary{colormaps}
\renewcommand{\vec}{\boldsymbol}
\usetikzlibrary{automata, arrows.meta, positioning, calc,shapes,patterns}

\usepackage{booktabs}

\begin{document}
%
\title{Thermodynamic inference with instruments subject to dead times}
\author{Alexander M. Maier}
\author{Emilia Kunz}
\author{Udo Seifert}

\affiliation{%
 II. Institut für Theoretische Physik, Universität Stuttgart, 70550 Stuttgart, Germany
}%
\date{\today} 

\begin{abstract}
In experimental settings, measurement devices have a finite time resolution leading to stroboscopic measurements or, more general, to observations with dead times. These dead times may follow a distribution determined by processes within the measurement device. They act as coarse-graining in observations and can, in general, lead to a modified measured statistics such that thermodynamic quantities can no longer be inferred directly. Our strategy to deal with these effects and to nonetheless infer information about the kinetics and the thermodynamics of an observed Markov network is based on inferring complex decay rates of measurable quantities. With this strategy, we compensate for dead times allowing us to reconstruct the full generator for, in principle, visible systems and to use extant inference methods proven for observations without dead times. Moreover, we prove new lower bounds on the entropy production rate. Notably, one of these bounds tightens an extant one and another of these bounds is a new type of lower bound. The latter highlights that bounds based on waiting times can be superior to estimators based on measured transition probabilities between observable states.
\end{abstract}
\maketitle

\section{Introduction}
Small systems on the nano- and microscale, such as proteins \cite{bowm10,stig11,chod14,voll24}, single biomolecules like molecular motors \cite{alem15,kolo15,gnes18} and biochemical reaction networks \cite{schm07,ge12,rao16,ould17,peno22} are affected by thermal noise and thus follow a stochastic dynamics. Stochastic thermodynamics \cite{seki10,jarz11,vand15,peli21,shir23,seif25} is a framework describing the thermodynamic properties of these systems by assuming an underlying Markovian dynamics. Whereas a complete description requires all relevant degrees of freedom to be known or accessible, often not all of them are in experimental settings. The growing field of thermodynamic inference studies these coarse-grained observations in which information about underlying microscopic degrees of freedom may be hidden. Methods and strategies developed within this field therefore aim at extracting information about kinetic and thermodynamic quantities, where the entropy production rate is arguably the most prominent target of inference \cite{seif19,dieb25}.

Real-world measurement devices often yield stroboscopic measurements \cite{stig12,wen19,nich21}, i.e., measurements at a fixed rate. More generally, the time between successive measurements can even follow a distribution \cite{stig12,wen19}, e.g., as a consequence of fluctuations or due to an internal process of the detector. Likewise, a detector subject to dead times $\tau$ misses out on any, in principle, observable event during a dead time subsequent to registering an earlier event. Time intervals between observations then are a sum of a dead time and a first-passage time to the next observable event. In the special case of a detector that always registers a signal immediately after the end of a fixed dead time, the observations are stroboscopic. Time intervals between stroboscopic measurements are thus a special form of dead times which we will subsume with the latter notion throughout. All types of dead times create an additional layer of coarse-graining in observations and are common imperfections of measurement devices in experiments \cite{mich07,deni07,mika16,lern18,elf19,poud20,lau23}.

Developing, here, strategies and methods for thermodynamic inference based on observations with measurement devices subject to dead times broadens the scope of inference tools towards observations in real-world scenarios. We thereby continue the discussion of effects imperfect measurement devices have on thermodynamic inference. This topic has recently sparked interest in the form of faulty coarse-graining \cite{vdm25,bao25a,ging26} and of an apparent asymmetry in observations due to blackouts of the detector \cite{ferr25,maie26}. These publications, however, assume perfect temporal resolution of observations, which is one limit that we recover in our work.

Other extant strategies require perfect statistics, i.e., perfect detectors, for infering kinetic and thermodynamic information about the underlying system. While some of these tools yield topological information \cite{maie25,zhao25,kolc26} or speed limits \cite{\REFSspeedlimits} for the dynamics of the underlying Markov network, a plethora of methods target the entropy production rate \cite{\REFSeprothers}. The arguably two most well-known types of lower bounds on the entropy production of the underlying network are the thermodynamic uncertainty relation (TUR) \cite{\REFStur} with its variants and generalizations \cite{\REFSturgen} and waiting-time-based estimators \cite{\REFSwtdestimators}. TURs or TUR-like estimators use the mean and the variance of a fluctuating counting observable for inference. Estimators based on waiting-time distributions, in contrast, leverage the fact that these distributions are coarse-grained path weights. Since perfect time resolution is the ideal limit of observations subject to dead times, we will develop strategies for different scenarios that allow us to use these extant results. In addition, we will prove two new types of lower bounds on the entropy production of the underlying system.

This manuscript is structured as follows. In Sec. \ref{sec:setup}, we describe the assumed underlying dynamics and observation scenarios before introducing dead times and their effect on observations. In addition, we state a technical assumption about inferring a function that is a weighted sum of decaying exponentials from given data in Sec. \ref{sec:a_for_inference}. In Sec. \ref{sec:fixdt}, we discuss thermodynamic inference for all observation scenarios in combination with the cases of fixed dead times. We then focus on inference based on observations subject to distributed dead times in Sec. \ref{sec:distrdt}. We conclude with a summary and an outlook in Sec. \ref{sec:conclpersp}.

\section{Setup}\label{sec:setup}
\subsection{Basic network}
\begin{figure*}
  \centering
  \includegraphics[scale=1]{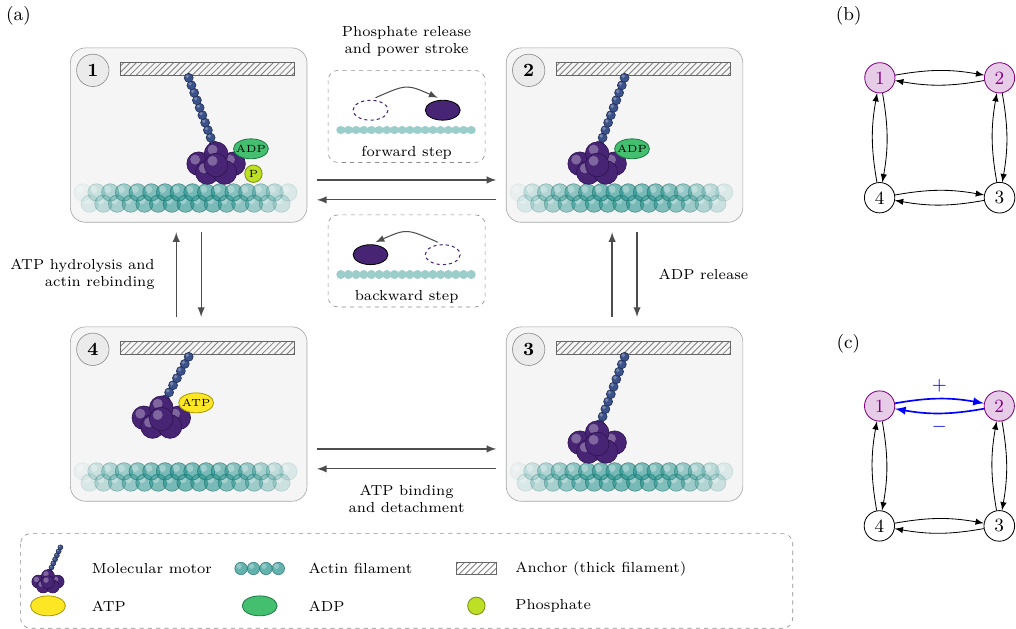}
  \caption{Simple model of a molecular motor inspired by Myosin II and Ref. \cite{elkr23}.
    (a) Four-state network generating movement via a simple molecular motor attached to an anchor. All states are visible and the preferred direction of the cycle is clockwise. If adenosine diphosphate (ADP) and phosphate are bound to the motor head, the motor can perform a ``forward step'' via a power stroke during which phosphate is released and the actin filament, which is the part that actually moves over several cycles, is pushed to the left. Following the preferred direction, the motor releases ADP in a next transition and then binds adenosine triphosphate that makes the motor detach from the actin in another transition. During the transition completing the cycle, the motor hydrolyzes the bound ATP and then rebinds at the actin filament.
    (b) Coarse-grained system from (a) in which only states $1$ and $2$ are visible.
    (c) The network (a) is hidden except for the visible transitions $+ = 1\to 2$ and $- = 2\to 1$ during which the motor moves forward or backward.}
  \label{fig:simple_model_example}
\end{figure*}

We consider systems that, on a microscopic level of description, follow a Markovian dynamics on a set of $N$ discrete states $\{i,j,\dots\}$ with irreducible topology, i.e., with at least one path of one or more transitions between any two states. Transitions occur in such a Markov network between adjacent states $i$ and $j$ with rates $k_{ij}(t) > 0$ from $i$ to $j$ and with $k_{ji}(t) > 0$ in the reverse direction, as illustrated with a simple example in Figure \ref{fig:simple_model_example}. For simplicity, we will restrict ourselves to time-independently driven systems, i.e., to constant rates $k_{ij}$. These rates form the generator
\begin{align}
  \bm{L}_{ij} \equiv k_{ji} - \delta_{i,j}\sum_{l} k_{jl}
  \label{def:generator}
\end{align}
of the stochastic dynamics that determines the time evolution of the vector $\bm{p}(t) = (p_1(t),\dots ,p_N(t))^\transpose$ of occupation probabilities via the master equation
\begin{align}
  \partial_t \bm{p}(t) = \bm{L}\bm{p}(t).
  \label{eq:mastereq}
\end{align}
The propagator
\begin{align}
\bm{U}(t) = e^{\bm{L}t} \label{eq:propagator}
\end{align}
with elements $\bm{U}_{ji}(t) = \propagator{i}{j}{t}$ yields the probability to find the system at time $t$ in state $j$ given that it is at the initial time $t_0 = 0$ in $i$. Here, we have set $t_0 = 0$ since only time intervals matter for a constant $\bm{L}$.
The largest eigenvalue $0$ of the generator \eqref{def:generator} corresponds to the steady state $\bm{p}^s = (p_1^s,\dots ,p_N^s)^\transpose$ in which we assume the network to be. Its mean entropy production rate (EPR) thus attains the simple form \cite{peli21,shir23,seif25}
\begin{align}
  \sigma = \sum_{ij}p_i^sk_{ij}\ln\frac{k_{ij}}{k_{ji}}.
  \label{eq:epr_ness}
\end{align}

An observer having access to the full Markov network is able to determine all its kinetic and thermodynamic quantities. We call this most basic case \textbf{Scenario \scenarioNew} for later reference.
We will gradually modify the capabilities of the observer.
\subsection{Scenarios of observations with coarse-graining}
\scenarioSection{Partially observed states}
We start by assuming that only a few states are observable on a coarse-grained level like in the example shown in Fig. \ref{fig:simple_model_example} (b). There are two complementary ways to describe the dynamics of the observed system based on measurements. First, we use the propagator of the effective dynamics with a coarse-grained state $H$ that contains all hidden states. In the presence of such a coarse-grained state $H$, the effective dynamics on the combined set of observable states $i,j,\dots$ and $H$ is non-Markovian, i.e., the effective propagator does not have the simple form as in Eq. \eqref{eq:propagator}. Propagator elements $\propagator{i}{j}{t}$ are still the same as in Scenario \ref{scen:0}. However, the elements for which the system visits $H$ are weighted sums of the form
\begin{align}
  \propagator{\alpha}{\beta}{t} = \sum_{i\in\alpha, j\in\beta} \pss{i\vert\alpha} \propagator{i}{j}{t} \label{eq:eff_propagator}
\end{align}
with $\alpha,\beta\in\{i,j,\dots,H\}$ and the conditional probability $\pss{i\vert\alpha}$ for the system to be in state $i$ if $\alpha$ is observed. These elements thus hide information on the microscopic dynamics and we can no longer determine quantities like the EPR exactly.

The second description of the dynamics focuses on waiting times between observations of successive observable states. Since these observations determine the state of the network completely and, thus, are sufficient to predict the future stochastic evolution, we call them Markovian. The hidden dynamics between them leads to a non-Markovian observed dynamics.
Waiting-time distributions (WTDs)
\begin{align}
  \wtdpsi{i}{j}{t} \equiv P(j,t\vert i,0), \label{def:wtd_states}
\end{align}
i.e., the probability to observe $j$ next after waiting time $t$ given a detection of state $i$, are a natural way to describe this dynamics. Here, we assume for WTDs \eqref{def:wtd_states} that waiting times start with a jump out of state $i$ and end with a jump into $j$. The distributions are normalized, $\sum_j\int_0^\infty \wtdpsi{i}{j}{t} \dd{t} = 1$. With the mean rate $\nu_i$ of transitions into $i$, they yield the entropy estimator \cite{vdm22b}
\begin{align}
  \eprswtd &\equiv \sum_{i,j} \int_0^\infty \nu_i \wtdpsi{i}{j}{t} \ln\frac{\wtdpsi{i}{j}{t}}{\wtdpsi{j}{i}{t}} \dd{t} \notag \\
           &= \sum_{i,j} \int_0^\infty\dd{t} \nu_i \wtdpsi{i}{j}{t} \ln\frac{\nu_i \wtdpsi{i}{j}{t}}{\nu_j \wtdpsi{j}{i}{t}} \leq \sigma, \label{def:estimator_WTD_states}
\end{align}
which is a lower bound of the mean entropy production rate \eqref{eq:epr_ness} of the underlying Markov network. The subscript WT-S stands for waiting times between states.

\scenarioSection{Partially observable transitions}
Transitions of a Markov network are Markovian events as observations of states are since, with each transition, the system jumps into a unique state. We now assume that an observer has access to only a few pairs of a discernible transition $I_+ = i\to j$ and its reverse $I_- = j\to i$ as in the simple example in Figure \ref{fig:simple_model_example} (c). We will call such pairs of transitions a link $\link{I} \equiv (I_+,I_-)$. The time-reversal operation, marked by a tilde, can then be seen as replacing one transition of a link by the other, i.e., $\widetilde{I_+} = I_-$ and $\widetilde{I_-} = I_+$.
Moreover, we define WTDs
\begin{align}
  \wtdpsi{I}{J}{t} \equiv P(J,t\vert I,0) \label{def:wtd_transitions}
\end{align}
similar to those in Scenario \ref{scen:1}. They lead to the lower bound \cite{vdm22,haru22}
\begin{align}
  \eprSM \equiv \sum_{IJ}\int_0^\infty \nu_I \wtdpsi{I}{J}{t} \ln\frac{\wtdpsi{I}{J}{t}}{\wtdpsi{\tilde{J}}{\tilde{I}}{t}} \dd{t} \leq \sigma \label{def:estimator_WTD_trans}
\end{align}
on the EPR of the underlying Markov network, where $\nu_I$ is the mean rate of transition $I$.

Being able to observe transitions of a link $\link{I}$ with $I_+ = i\to j$ also yields trajectories of length $t$ of a fluctuating current $\hat{j}_{ij}(t) = \hat{n}_{ij}(t)/t$. Its integrated version $\hat{n}_{ij}(t)$ increases by one for a transition $I_+$ and decreases by one for a jump $I_-$. The mean and diffusion coefficient of $\hat{j}_{ij}(t)$ is $j_{ij} = \nu_{I_+} - \nu_{I_-}$ and $D = \lim_{t\to\infty} t\Var(\hat{j}_{ij}(t))/2$, respectively. Using these two cumulants of the fluctuating current, the TUR \cite{bara15,ging16}
\begin{align}
  \eprTUR \equiv \frac{j^2}{D} \leq \sigma \label{def:TUR}
\end{align}
yields an alternative lower bound on the mean EPR of the underlying network.

\scenarioSection{Markovian events}
Markovian events are observations that can be described as registering a microscopic state or a discernible transition of an observable link on some underlying level of dynamics. Arbitray sets of these Markovian events $\mei,\mej,\dots$ are accessible to an observer in this scenario. The corresponding WTDs
\begin{align}
  \wtdpsi{\mei}{\mej}{t} \equiv P(\mej,t\vert \mei,0) \label{def:wtd_ME}
\end{align}
between two successive events $\mei$ and $\mej$ and the mean rate $\nu_{\mei}$ of event $\mei$ lead to a lower bound \cite{vdm22b}
\begin{align}
  \eprME \equiv \sum_{\mei,\mej} \int_0^\infty \nu_{\mei} \wtdpsi{\mei}{\mej}{t} \ln\frac{\wtdpsi{\mei}{\mej}{t}}{\wtdpsi{\tilde{\mej}}{\tilde{\mei}}{t}} \dd{t} \leq \sigma \label{def:estimator_WTD_ME}
\end{align}
on the mean EPR $\sigma$.

\scenarioSection{Coarse-grained Markovian events}
This scenario generalizes Scenarios \ref{scen:1} to \ref{scen:3} to an observer who has access to a few coarse-grained states or to a few sets of indiscernible transitions, which we dub blurred transitions, or to a combination of these. For thermodynamic inference based on WTDs in these cases, the coarse-grained events need to be of specific types. Whereas we can treat coarse-grained states $\alpha,\beta,\dots$ like the hidden $H$ in Scenario \ref{scen:1} before, blurred transitions are more subtle. If transitions and their time reverses lead to the same observation, the blurred transition $\alpha = \tilde{\alpha}$ behaves state-like, i.e., is even, under time reversal. The second type of blurred transition $\alpha_s,\beta_s,\dots$ with $s\in\{+,-\}$ is odd under time reversal. This current-like behavior relies on the transition $I$ contributing to $\alpha_s$ and $\tilde{I}$ contributing to the reverse blurred transition $\widetilde{\alpha_s}$. These coarse-grained events therefore generalize the concept of a link from Scenario \ref{scen:2}. Note that we will use indices $s$ for coarse-grained events only to highlight that they are odd under time reversal while we omit them otherwise for better readability. For these two types of blurred transitions, we use the conditional probability $\condp{I}{\alpha}$ for $I$ when observing $\alpha$ and sum over all transitions contributing to the same blurred one to get waiting-time distributions
\begin{align}
  \wtdpsi{\alpha}{\beta}{t} \equiv \sum_{I\in\alpha} \sum_{J\in\beta} \condp{I}{\alpha} \wtdpsi{I}{J}{t}. \label{def:wtd_cgME}
\end{align}
The distributions for a sequence of one Markovian event and a coarse-grained one follow similarly. These waiting-time distributions then lead to the lower bound \cite{erte24,seif25a}
\begin{align}
  \eprcgMEe \equiv \frac{1}{2}&\left[\sum_{\alpha\beta}\int_0^\infty \nu_\alpha\wtdpsi{\alpha}{\beta}{t}\ln\frac{\wtdpsi{\alpha}{\beta}{t}}{\wtdpsi{\tilde{\beta}}{\tilde{\alpha}}{t}} \dd{t}\right. \notag \\ &\quad+\left. \sum_\alpha \nu_\alpha\ln\frac{\nu_\alpha}{\nu_{\tilde{\alpha}}}\right] \leq \sigma, \label{eq:eprcgME}
\end{align}
where $\nu_\alpha = \sum_{I\in\alpha}\nu_I$ and $\alpha,\beta$ are odd or even events.

\subsection{Dead times}
\begin{figure}
  \centering
  \includegraphics[scale=1]{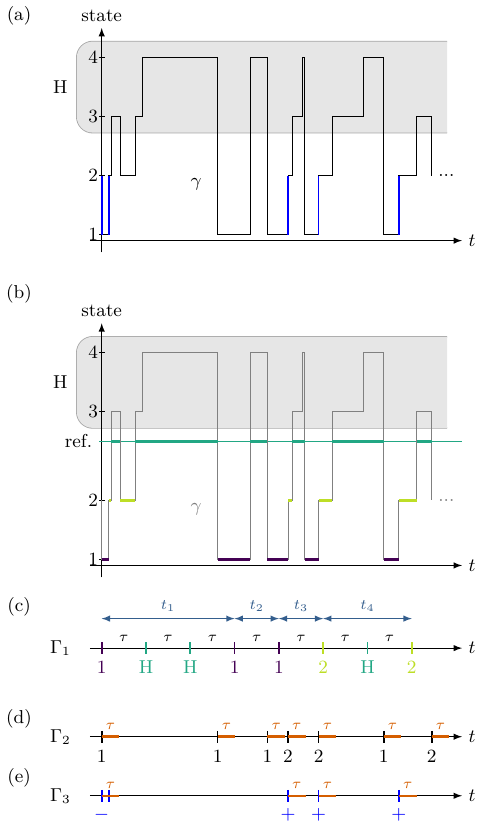}
  \caption{Effect of fixed dead times on recording a trajectory of a Markov network.
    (a) Microscopic trajectory $\gamma$ of the four-state network in Fig. \ref{fig:simple_model_example}. In Scenario \ref{scen:1}, states $3$ and $4$ are hidden and thus lumped into $H$. In Scenario \ref{scen:2}, in contrast, only transitions $+= 1\to 2$ and $-=2\to 1$ (blue) are observable.
    (b) Fictitious measurement of $\gamma$ from (a) in Scenario \ref{scen:1} without dead times. The detections of the reference signal ``ref.'' (green), which renders $H$ noticeable, and of states $1$ (purple) and $2$ (lightgreen) are highlighted with thick colored lines.
    (c) Detection of $\gamma$ as $\Gamma_1$ in the same scenario as in (b), using a device subject to a fixed dead time $\tau$. The stroboscopic detections are marked in colors matching (b). The intervals $t_{l\geq 1}$ are apparent waiting times between the observable states $1$ and $2$.
    (d) Observation of $\gamma$, which is assumed to start in state $1$, in Scenario \ref{scen:1} with fixed dead time $\tau$ and without reference signal denoted as $\Gamma_2$. Here, only states $1$ and $2$ are registered.
    (e) Coarse-grained trajectory $\Gamma_3$ in Scenario \ref{scen:2} resulting from $\gamma$ with a device subject to the fixed dead time $\tau$. Only the labeled transitions of the link $1\leftrightarrow 2$ are detected.}
  \label{fig:deadtimes_in_traj_setup}
\end{figure}

Scenarios \ref{scen:0} to \ref{scen:4} assume perfect measurement devices. In the following sections, we will discuss these scenarios with an additional layer of coarse-graining caused by a measurement device subject to dead times $\tau$. We start with the simplest case of a fixed dead time. This case is equivalent to stroboscopic observations for Scenario \ref{scen:0}, which we illustrate in Fig. \ref{fig:deadtimes_in_traj_setup}. For scenarios with observations of a few state-type events, we also have stroboscopic measurements if a reference signal triggers the next dead time whenever the last one ends and the system is in a hidden state. Examples of such mechanisms triggering a new dead time are a reference signal that differs from the signals of all observable states or a clock (signal) that opens and directly shuts the detector periodically after a time $\tau$.
Observing state-type events without reference signal leads to waiting times being a sum of the dead time $\tau$ and a first-passage time $t$. These observations are therefore like those in scenarios with observable transition-type events as shown in Fig. \ref{fig:deadtimes_in_traj_setup}.

In both of these two subcases for fixed dead times, being able to extend the dead time will provide valuable information for inference. One way to achieve this extension in an experiment is shutting the detector for longer than its actual dead time. In the special case of a stroboscope, we can simply decrease its frequency. Whenever we will need the assumption of being able to extend dead times, we will mention it explicitly rather than assuming it throughout the following sections.

After discussing the simple case of fixed dead times for all scenarios, we will discuss more general settings with dead times following an arbitrary distribution $p(\tau)$ in Sec. \ref{sec:distrdt}. This distribution is an inherent property of the measurement device. The simple example with fixed dead times in Fig. \ref{fig:deadtimes_in_traj_setup} therefore highlights the importance of treating both the system under observation and the measurement device for thermodynamic inference.
\subsection{Assumption on inferring complex decay rates from data} \label{sec:a_for_inference}
For the analysis in the next sections, we will use the following assumption. Consider a real function of the form
\begin{align}
  f(t) = \sum_{l=1}^N c_l e^{\lambda_l t} \label{eq:fct_for_Laplace}
\end{align}
with complex coefficients $c_l\in\mathbb{C}$ and decay rates $\lambda_l = \lambda_{R,l} + i\lambda_{I,l}$ labeled such that $0 \geq \lambda_{R,1} \geq \dots \geq \lambda_{R,N}$ holds for their real parts. The function is assumed to be accessible for times $t$ larger than $t_0 \geq 0$. We assume being able to effectively fit a function of the form \eqref{eq:fct_for_Laplace} to given data thus determining all decay rates $\lambda_l$ and all $c_l$. In a perfect world given enough time and computing resources, we could directly fit to a continuous function. This is infeasible in real-world scenarios with finite statistics. In this case, we could alternatively use, e.g., Prony's algorithm \cite{weis63,plon14} or one of its more noise-robust relatives \cite{hua89,hua90,sark95}, some of which yield the $\lambda_l$ and require additional fitting for the $c_l$. In the following sections, we will refer to these methods, which can be chosen depending on factors like the data and their quality, collectively as ``fitting''.

\section{Fixed dead time} \label{sec:fixdt}
\subsection{Scenario \ref{scen:0}: Fully detectable network}
Stroboscopic measurements of completely detectable Markov networks like the one in Fig. \ref{fig:simple_model_example} (a) are the simplest case of measurements with dead times. Knowing the state of the system stroboscopically yields the propagator \eqref{eq:propagator}, $\bm{U}(\tau)$, for the dead time $\tau$. The means provided by Ref. \cite{baue25} then allow us to infer bounds on thermodynamic quantities or, for $\tau$ smaller than a threshold, to determine the full generator and therefore any kinetic or thermodynamic quantity describing the system. Assuming we can extend the dead time $\tau$, e.g., by covering the detector or by decreasing the frequency of a stroboscope, we can always reconstruct the full generator by fitting as discussed in Sec. \ref{sec:a_for_inference}.

\subsection{Scenario \ref{scen:1}: A few visible states} \label{sec:fixtau_visstates}

\subsubsection{With reference signal or stroboscopic observations} \label{sec:fixtau_visstates_wrs}
In Scenario \ref{scen:1}, we are able to observe all states including the lumped hidden one after a dead time when using a reference signal. These observations yield the effective propagator element \eqref{eq:eff_propagator}, $\propagator{\alpha}{\beta}{\tau}$, for each pair $\alpha\to\beta$ of states $\alpha,\beta\in\{i,j,\dots,H\}$. Dividing the number $n_\alpha$ of observations of state $\alpha$ by the total number $n_\text{tot}$ of observations along a sufficiently long trajectory leads to the stationary probabilities $\pss{\alpha} = n_\alpha / n_\text{tot}$. Using these accessible quantities, the estimator
\begin{align}
  \eprcgU(\tau) &\equiv \frac{1}{\tau}\sum_{\alpha\beta}\pss{\alpha}\propagator{\alpha}{\beta}{\tau}\ln\frac{\propagator{\alpha}{\beta}{\tau}}{\propagator{\beta}{\alpha}{\tau}} \leq \sigma \label{eq:eprcgU}
\end{align}
provides a lower bound on the EPR \eqref{eq:epr_ness} of the underlying Markov network. We prove inequality \eqref{eq:eprcgU} in App. \ref{app:proof_cgStates_pkUestimators}. Here, the subscript cP stands for coarse-grained propagator.

From observations in this setting, we can also determine apparent waiting times $t$ between two successive observable states $i$ and $j$ by adding all dead times between them as shown in Fig. \ref{fig:deadtimes_in_traj_setup} (c). The distribution $\wtdPsi{i}{j}{t}$ of these apparent waiting times follows from their histogram conditioned on $i\to j$ with normalization as for the WTDs \eqref{def:wtd_states}. Its analytical expression with $t=m\tau$ is
\begin{align}
  &\wtdPsi{i}{j}{t} = \sum_{n = 0}^\infty \wtdPsiAmp{i}{j}{(n+1)\tau}\delta[m-(n+1)] \notag \\ &= \sum_{n=0}^\infty \left[\prod_{l=0}^{n-1} \sum_{i_{l+1}\in H} \propagator{i_l}{i_{l+1}}{\tau}\right] \! \propagator{i_n}{j}{\tau}\delta[t - (n+1)\tau], \label{def:apparentWTD}
\end{align}
where $i_0 = i$, $\propagator{i_l}{i_{l+1}}{\tau}$ are elements of the propagator \eqref{eq:propagator} with hidden states $i_{l+1}$ and $\delta[.]$ is the $\delta$-distribution.
Using matrix notation, the amplitudes $\wtdPsiAmp{i}{j}{(n+1)\tau}$ evaluated at fixed $t = (n+1)\tau$ take the simple form
\begin{align}
  \wtdPsiAmp{i}{j}{(n+1)\tau} &= \langle \vec{1}, \bm{P}_j\bm{U}(\tau)[\bm{P}_\text{abs}\bm{U}(\tau)]^{n} \boldsymbol{\delta}_i \rangle / \tau \label{def:apparentWTD_amplitude}
\end{align}
with the standard scalar product $\langle . , .\rangle$ for real vectors. In addition, this expression makes use of the vector $\vec{1} = (1,1,\dots,1)^\intercal$, the matrix $\bm{P}_j$ that projects onto state $j$, the matrix $\bm{P}_\text{abs}$ that projects onto the hidden states of the network thereby leading to absorption for observable states, and the vector $\boldsymbol{\delta}_i = (\delta_{ij})_j$ that uses the Kronecker $\delta_{ij}$ to enforce a start in state $i$.

\begin{figure}
  \centering
  \includegraphics[scale=1]{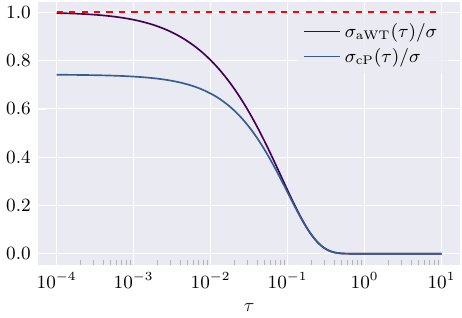}
  \caption{Comparison between the estimators \eqref{eq:eprcgU} and \eqref{eq:epr_strobpsi} for the Markov network in Fig. \ref{fig:simple_model_example} (b) in terms of the fraction they recover from the EPR $\sigma$ of the underlying network as a function of the dead time $\tau$. The randomly chosen transition rates are $(k_{12},k_{23},k_{34},k_{41},k_{14},k_{43},k_{32},k_{21}) = (5.2, 6.8, 4.0, 3.5, 1.0, 0.5, 1.0, 0.6)$.}
  \label{fig:strobo_estimator}
\end{figure}

The distributions \eqref{def:apparentWTD} with amplitudes \eqref{def:apparentWTD_amplitude} yield the lower bound
\begin{align}
  \eprstrobpsi(\tau) &\equiv \sum_{i,j}\sum_{n=1}^\infty\tau \nu_i \wtdPsiAmp{i}{j}{n\tau}\ln\frac{\wtdPsiAmp{i}{j}{n\tau}}{\wtdPsiAmp{j}{i}{n\tau}} \leq \sigma \label{eq:epr_strobpsi}
\end{align}
for which we interpret $\pss{i}/\tau \equiv \nu_i$ as the mean rate at which $i$ is observed in a sufficiently long trajectory. This estimator, based on apparent waiting times, is a special case of the lower bound \eqref{eq:epr_distrtaupsi}, which we prove in App. \ref{app:proof_deadtimewtd_based_estimator}. In Fig. \ref{fig:strobo_estimator}, we compare estimator \eqref{eq:epr_strobpsi} to the lower bound \eqref{eq:eprcgU} that is based on accessible, potentially coarse-grained, propagator elements. This comparison illustrates that the EPR estimator \eqref{eq:epr_strobpsi}, which is based on distributions \eqref{def:apparentWTD}, makes use of more information about the hidden dynamics than the estimator \eqref{eq:eprcgU}.

We assume now being able to prolong dead times. We, therefore, get all effective propagator elements \eqref{eq:eff_propagator} and the distributions \eqref{def:apparentWTD} for all dead times $\tau$ larger than the smallest dead time $\tau_0 > 0$ from observations. Applying a fitting procedure as mentioned in Sec. \ref{sec:a_for_inference} to these functions yields their full functional form. Hence, we can determine the estimators \eqref{eq:eprcgU} and \eqref{eq:epr_strobpsi} for all dead times $\tau\geq 0$ and, in particular, their limits for $\tau\to 0$, i.e., their maximum value. Taking this limit $\tau\to 0$ of the obtained $\propagator{\alpha}{\beta}{\tau}$ results in, potentially effective, transition rates
\begin{align}
  k_{\alpha\beta} \equiv \lim_{\tau \to 0} \propagator{\alpha}{\beta}{\tau}/\tau = \sum_{i\in\alpha,j\in\beta} \pss{i\vert\alpha}k_{ij}.
\end{align}
Based on these rates, the estimator
\begin{align}
  \eprcgpk &\equiv \sum_{\alpha\beta}\pss{\alpha} k_{\alpha\beta}\ln\frac{k_{\alpha\beta}}{k_{\beta\alpha}} \leq \sigma, \label{eq:eprpk_cg}
\end{align}
which we derive in App. \ref{app:proof_cgStates_pkUestimators}, is equivalent to the limit $\tau\to 0$ of the lower bound \eqref{eq:eprcgU} on $\sigma$. Its subscript cTR stands for coarse-grained transition rates.

\subsubsection{Without reference signal} \label{sec:fixtau_visstates_wors}
The natural description of the observed dynamics of systems in Scenario \ref{scen:1} using a measurement device subject to fixed dead times $\tau$ without reference signal is based on conditional path weights. In particular, this description makes use of trajectory snippets $\snippeto{i}{j}{t'}$ of length $t'$ that start with the observation of a state $i$ and end with the detection of the next observable state $j$. The path weight $\pathw{\Gamma\vert i_0}$ of the full trajectory $\Gamma$ conditioned on the first observed state $i_0$ factorizes at these observations into conditional path weights
\begin{align}
  \mathcal{P}[\snippeto{i}{j}{t'}|i] &= \propagator{i}{j}{\tau}\delta(t' - \tau) \notag \\ &+ \sum_{k\in H}\propagator{i}{k}{\tau}\fpt{k}{j}{t'-\tau}\theta(t'-\tau). \label{eq:pwfixed1_states}
\end{align}
The theta function has the sole purpose of ensuring that the expression vanishes up to the dead time $\tau$. The system first evolves according to the propagator to some state $k$ and then follows a dynamics where observable states are absorbing, which leads to first-passage-time distributions $\fpt{k}{j}{t'-\tau}$ as explained below. Indicating the dependence on $\tau$, which is implied in Eq. \eqref{eq:pwfixed1_states}, explicitly highlights the independence of dead time $\tau$ and waiting time $t = t'-\tau$ in this expression. Since this path weight \eqref{eq:pwfixed1_states} is, moreover, equivalent to the observable waiting-time distribution based on the sequence $i\to j$,
\begin{align}
  \wtdpsiobs{i}{j}{t,\tau} &= \propagator{i}{j}{\tau}\delta(t) + \sum_{k\in H}\propagator{i}{k}{\tau}\fpt{k}{j}{t}, \label{eq:wtdobsfixed1_states}
\end{align}
we use the latter throughout.

The waiting-time distributions \eqref{eq:wtdobsfixed1_states} contain a non-vanishing contribution of first-passage times. They are thus a sum of products involving exponentials with decay rates from the underlying system and from its absorbing network, respectively. The absorbing network results from rerouting transitions into observable states to auxiliary ones, similar to the procedure in Refs. \cite{seki22,vdm22}. Thus, setting off-diagonal elements of the generator \eqref{def:generator} corresponding to transitions into observable states to zero leads to the absorbing generator
\begin{align}
  (\Labss)_{ij} \equiv \begin{cases} 0 & \text{for observable } i \text{ with } i \neq j, \\ k_{ji} & \text{for hidden } i \text{ with } i \neq j, \\ -\sum_l k_{il} & \text{for } i = j. \end{cases} \label{def:absL_states}
\end{align}
We characterize the terms contributing to the distribution \eqref{eq:wtdobsfixed1_states} consecutively.

We start by determining the distributions $\wtdpsiobs{i}{j}{t,\tau}$ for varying $\tau$, which is accessible since we can always cover the detector for longer than its actual dead time. Moreover, $\tau$ is the first time $t'$ for which the probability density \eqref{eq:pwfixed1_states} does not vanish. The right-sided limit of vanishing waiting times $t$ of these distributions yields
\begin{align}
  \lim_{t\to 0^+}\wtdpsiobs{i}{j}{t,\tau} &= \sum_{k\in H}\propagator{i}{k}{\tau} k_{kj}
\end{align}
while we get the contribution $\propagator{i}{j}{\tau} \delta(t)$ for $t=0$.
Fitting a weighted sum of decaying exponentials, i.e.,
\begin{align}
  \lim_{t\to 0^+}\wtdpsiobs{i}{j}{t,\tau} &= \sum_l c_l e^{\lambda_l\tau}, \label{res:propagatorElementLaplace_states}
\end{align}
as mentioned in Sec. \ref{sec:a_for_inference} yields the eigenvalues $\lambda_l$ of the propagator. Adding their multiplicities provides the number of rows of the generator \eqref{def:generator} and thus the exact number of states in the underlying system as a side product.

Knowing all $\lambda_l$ allows us to determine the eigenvalues $\mu_k$ of the absorbing generator \eqref{def:absL_states}. Repeating the fitting for varying waiting time $t$ and fixed $\tau$ leads to all $\mu_k$ and to the real constants $c_{lk}$ in
\begin{align}
  \wtdpsiobs{i}{j}{t,\tau} - \propagator{i}{j}{\tau} \delta(t) &= \sum_{lk} c_{lk} e^{\lambda_l\tau + \mu_k t}.
\end{align}
For $\tau\to 0$, this analytical expression for the observed distribution \eqref{eq:wtdobsfixed1_states} yields the waiting-time distribution
\begin{align}
  \wtdpsi{i}{j}{t} &= \lim_{\tau\to 0} \frac{\wtdpsiobs{i}{j}{t,\tau}}{\tau\nu_{i}/\pss{i}} = \frac{k_{ij}}{\Gamma_i}\delta(t) + \sum_{k\in H} \frac{k_{ik}}{\Gamma_i}\fpt{k}{j}{t}. \label{infeq:wtd_states}
\end{align}
Its waiting times start with a transition out of $i$ and end with one into $j$. Moreover, the fraction $\nu_{i}/\pss{i}$ of the mean rate $\nu_{i}$ of transitions out of state $i$ and steady-state probability $\pss{i}$ of $i$, i.e., the escape rate $\Gamma_i = \sum_{l}k_{il}$ of $i$, can be obtained from the normalization condition $\sum_j \int_0^\infty\wtdpsi{i}{j}{t}\dd{t} = 1$ or based on measurements we describe in the following. This procedure, thus, grants access to the WTDs $\wtdpsi{i}{j}{t}$ we would find for measurements with perfect devices, which do not suffer from dead times.

\begin{figure}
  \centering
  \includegraphics[scale=1]{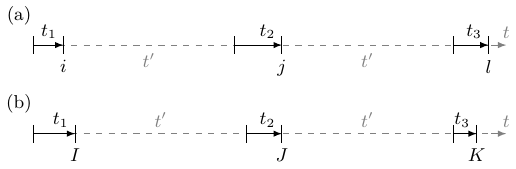}
  \caption{Measurement protocol for determinig mean rates of, in principle, observable states $i,j,k,\dots$ (a) and transitions $I,J,K,\dots$ (b). The following two steps are repeated to gather sufficient statistics. First, we turn the detector on and measure the time $t_{l\geq 1}$ until it detects a transition, which leads to a subsequent dead time. Second, we turn the detector off and wait for a time $t'$, which must be sufficiently long for the system to relax into its steady state, once the dead time of the detector is triggered. Detecting $I$ a number of $N_I$ times yields the mean rate $\nu_I = N_I /\sum_l t_{l}$ while the number $N_i$ of jumps into state $i$ yields $\nu_i = N_i/\sum_l t_l$.}
  \label{fig:meas_get_nui_nuI}
\end{figure}

The mean rate $\nu_i$ of jumps into or out of state $i$ can be inferred from a new measurement series as illustrated in Fig. \ref{fig:meas_get_nui_nuI} (a). We measure the time $t_l$ until the system jumps into an observable state $i$, cover the detector sufficiently long such that the system can be assumed to be in its steady state, and repeat. The number $N_i$ of jumps into $i$ then leads to the mean rate $\nu_i = N_i/\sum_l t_l$. These rates and the inferred WTDs yield the estimator \eqref{def:estimator_WTD_states} and thus a lower bound on the mean EPR $\sigma$.

A similar measurement yields the stationary occupation probabilities $\pss{i}$ in case they are not already known based on the normalization of WTD \eqref{eq:wtdobsfixed1_states}, $\nu_i$ and $\pss{i} = \nu_i/\Gamma_i$. Measuring a long trajectory while simulating a reference signal by uncovering the detector after a fixed time $\tau_s$, which is greater or equal to the minimum dead time of the detector, and directly covering it again yields records of all states including $H$. The number $N_\alpha$ of occurances of state $\alpha$ and the total number $N$ of times the detector has been uncovered results yield $\pss{\alpha} = N_\alpha/N$. These probabilities $\pss{i}$ then lead to the fractions $\nu_i/\pss{i}$, which we have determined via a normalization condition for the WTD \eqref{infeq:wtd_states} earlier, based on experimentally accessible quantities.

The knowledge of probabilities $\pss{i}$ can also be used to determine lower bounds on the mean EPR using the propagator element for a pair of observable states obtained from the term with $\delta(t)$ in all WTDs \eqref{eq:wtdobsfixed1_states}. Fitting these elements, as described above for $\wtdpsiobs{i}{j}{t,\tau}$, yields their full $\tau$ dependence. We can then use the $\pss{i}$, the $\propagator{i}{j}{\tau}$, and the $k_{ij} = \lim_{\tau\to 0}\propagator{i}{j}{\tau}/\tau$ to find the alternative lower bounds \eqref{eq:eprcgU} and \eqref{eq:eprpk_cg} on $\sigma$.

\subsection{Scenario \ref{scen:2}: Some visible pairs of transitions} \label{sec:fixtau_vistrans}
In Scenario \ref{scen:2}, conditional path weights of observed trajectory snippets $\snippeto{I}{J}{t'}$, which start after observing transition $I$ and end with the detection of the next transition $J$ after waiting time $t'$, describe the observable dynamics. Detecting a transition leads to a subsequent fixed dead time during which the system propagates freely. The conditional path weight of an observed snippet $\snippeto{I}{J}{t'}$ is thus given by
\begin{align}
  \mathcal{P}[\snippeto{I}{J}{t'}|I] &= \sum_k\propagator{I_2}{k}{\tau}\fpt{k}{J}{t'-\tau}\theta(t'-\tau),
\end{align}
where we sum over all states and $I_2$ is the final state of transition $I$. This path weight is equivalent to the observable WTD based on the sequence $I\to J$,
\begin{align}
  \wtdpsiobs{I}{J}{t,\tau} &= \sum_k\propagator{I_2}{k}{\tau}\fpt{k}{J}{t}, \label{eq:wtdobsfixed1_trans}
\end{align}
which we will use in the following assuming that it is known for dead times $\tau \geq \tau_0$ with minimal dead time $\tau_0$ of the detector.

The analysis of the WTDs \eqref{eq:wtdobsfixed1_trans} is similar to the one in Sec. \ref{sec:fixtau_visstates_wors} due to the similar form of observed WTDs. Here, the limit $t\to 0$ leads to
\begin{align}
  \lim_{t\to 0}\wtdpsiobs{I}{J}{t,\tau} &= \sum_k\propagator{I_2}{k}{\tau} \lim_{t\to 0}\fpt{k}{J}{t} \notag \\
  &= \sum_k\propagator{I_2}{k}{\tau} \delta_{k,J_1} k_{J} = \propagator{I_2}{J_1}{\tau}k_{J}, \label{infeq:propagator_trans}
\end{align}
where $J_1$ is the first state of the transition $J$ and $k_J$ its rate. Based on fitting as mentioned in Sec. \ref{sec:a_for_inference}, we find all complex decay rates $\lambda_l$ of the propagator \eqref{eq:propagator} and the constants $c_l$ in
\begin{align}
  \lim_{t\to 0}\wtdpsiobs{I}{J}{t,\tau} &= \sum_l c_l e^{\lambda_l\tau}.
\end{align}
Again, we find the exact number of states in the underlying system as a side result. Applying the fitting procedure to $\wtdpsiobs{I}{J}{t,\tau}$ for fixed $\tau$ yields the eigenvalues $\mu_k$ of the absorbing generator
\begin{align}
  (\Labst)_{ij} \equiv \begin{cases} 0 & \text{for observable } j\to i \text{ with  } i \neq j, \\ k_{ji} & \text{for hidden } j\to i \text{ with  } i \neq j, \\ -\sum_l k_{il} \hspace{-0.1cm} & \text{for } i = j, \end{cases} \label{def:absL_trans}
\end{align}
which results by deleting visible transitions in the generator \eqref{def:generator} as in Refs. \cite{seki22,vdm22}, and the real constants $c_{lk}$ in
\begin{align}
  \wtdpsiobs{I}{J}{t,\tau} &= \sum_{lk} c_{lk} e^{\lambda_l\tau + \mu_k t}.
\end{align}
Taking the limit of vanishing dead time $\tau\to 0$ of this analytical expression, we arrive at the WTD
\begin{align}
  \wtdpsi{I}{J}{t} &\equiv \fpt{I_2}{J}{t}
\end{align}
we would find for measurements with perfect devices, which do not suffer from dead times.

Before we continue with thermodynamic inference using inferred WTDs $\wtdpsi{I}{J}{t}$, we determine the mean rate $\nu_I$ for transitions $I$ as shown in Fig. \ref{fig:meas_get_nui_nuI} (b). We find these rates by repeatedly recording the pair $(t_l,I)$ with measurement duration $t_l$ up to the detection of the first observed transition $I$ and then turning the detector off for a sufficiently long time $t'$ for the system to relax into its steady state. Each mean rate 
\begin{align}
  \nu_I = N_I / \sum_l t_l
\end{align}
is then given as the ratio between the number $N_I$ of observed events $I$ and the sum of all recorded measurement durations. These rates then enable us to determine the lower bound \eqref{def:estimator_WTD_trans} on the EPR of the underlying system as if we were able to observe without dead times.

The mean rates $\nu_I$ of transitions $I=(ij)$ are a product of their transition rate $k_I$ and the steady-state probability $\pss{i} = \pss{I_1}$. Since the short-time limit, $t\to 0$, of waiting-time distributions of the form $\wtdpsi{\tilde{I}}{I}{t}$ equals the transition rate $k_I$, we find $k_I$ and $\pss{i}$ for all visible transitions \cite{maie24}.
Using these $k_I$ and $\pss{i}$, we arrive at the lower bound \cite{maie24}
\begin{align}
  \eprpk &\equiv \sum_{ij}\pss{i}k_{ij}\ln\frac{\pss{i}k_{ij}}{\pss{j}k_{ji}} \leq \sigma, \label{eq:eprpk_trans_partial}
\end{align}
where the sum runs only over pairs $ij$ that are visible transitions. This estimator is the limit $\tau\to 0$ of the bound
\begin{align}
  \eprU(\tau) &\equiv \frac{1}{\tau}\sum_{ij}\pss{i}\propagator{i}{j}{\tau}\ln\frac{\pss{i}\propagator{i}{j}{\tau}}{\pss{j}\propagator{j}{i}{\tau}} \leq \sigma, \label{eq:eprU_trans_partial}
\end{align}
which we can determine due to the knowledge of the propagator elements in Eq. \eqref{infeq:propagator_trans} and $k_J$.

\subsection{Scenario \ref{scen:2}: Recovering the TUR for a few observable links} \label{sec:fixtau_TUR}
The thermodynamic uncertainty relation \eqref{def:TUR} yields a complementary lower bound on the EPR \eqref{eq:epr_ness} based on the results of the analysis in the previous section.
For any, in principle, observable link $\link{I}$ with $I_+ = i\to j$ and mean current $j_{ij} = \nu_{I_+} - \nu_{I_-}$, the propagator elements $\propagator{i}{i}{t}$, $\propagator{i}{j}{t}$, $\propagator{j}{i}{t}$ and $\propagator{j}{j}{t}$ are inferable as shown in Sec. \ref{sec:fixtau_vistrans}. Thus, we can determine the diffusion coefficient corresponding to the current by virtue of the Green-Kubo relation
\begin{align}
  D = \int_0^\infty \mean{j_{ij}(t)j_{ij}(0)} - j_{ij}^2\dd{t}.
\end{align}
The mean in this relation can be rewritten as
\begin{align}
  \mean{j_{ij}(t)j_{ij}(0)} =& \mean{f_{ij}(t)f_{ij}(0) - f_{ij}(t)f_{ji}(0)}\notag \\ &+ \mean{ f_{ji}(t)f_{ji}(0)- f_{ji}(t)f_{ij}(0)},
\end{align}
where
\begin{align}
  \mean{f_{ij}(t)f_{ij}(0)} &= \pss{i}k_{ij}\propagator{j}{i}{t} k_{ij} + \pss{i}k_{ij}\delta(t), \\
  \mean{f_{ij}(t)f_{ji}(0)} &= \pss{j}k_{ji}\propagator{i}{i}{t} k_{ij}.
\end{align}
We can therefore use the TUR \eqref{def:TUR} to infer a lower bound on $\sigma$. More general, the current used for this entropy estimator could be a weighted sum of currents through observable links since this procedure works for such a weighted sum as well.

\subsection{Scenario \ref{scen:3}: Some observable Markovian events} \label{sec:fixtau_ME}
Markovian events, which are observable in this scenario, are generalizations of detections of states and transitions in Scenarios \ref{scen:0} to \ref{scen:2}. We can thus use the results of Secs. \ref{sec:fixtau_visstates} and \ref{sec:fixtau_vistrans} for thermodynamic inference based on an arbitrary set of observable Markovian events. With a reference signal as in Sec. \ref{sec:fixtau_visstates_wrs}, we can again infer effective propagator elements and stationary probabilities $\pss{\mei}$. The estimators \eqref{eq:eprcgU}, \eqref{eq:epr_strobpsi} and \eqref{eq:eprpk_cg} then lead to lower bounds on the EPR $\sigma$ of the underlying network.

For a mixture of state-like and transition-like events observed without reference signal, distributions based on trajectory snippets that start and end with a Markovian event describe the observed dynamics as in Secs. \ref{sec:fixtau_visstates_wors} and \ref{sec:fixtau_vistrans}. Following the analysis in these two sections, we find the WTDs \eqref{def:wtd_ME} that we would determine with a perfect measurement device, which is not subject to dead times. Based on these WTDs, we can therefore use the lower bound \eqref{def:estimator_WTD_ME} to get an estimate of $\sigma$ of the underlying system as if there was no dead time.

\subsection{Scenario \ref{scen:4}: A few observable coarse-grained Markovian events}
The results reported in previous sections almost entirely keep holding true in Scenario \ref{scen:4} with coarse-grained Markovian events that are in one of the following classes. State-like events of an underlying system may be lumped even if they are not adjacent in the underlying network. Coarse-grained current-like events $\alpha$, however, must be either odd having an observable time reverse $\tilde{\alpha}$, e.g., $\alpha_+$ and $\alpha_- = \widetilde{\alpha_+}$, or must be even under time reversal with $\tilde{\alpha} = \alpha$ as found in Ref. \cite{erte24}. In the latter case, a transition-like event $\mei_+$ and its time reverse $\mei_-$ contribute to the same observations $\alpha$. These types of coarse-grained Markovian events do not introduce an additional time-reversal asymmetry into the observations and thus allow for inferring thermodynamic information like the entropy production rate of the underlying system.

The methods applied to analyze and to infer information from measured quantities in the previous sections remain applicable here. In particular, with inferred effective propagator elements as in Sec. \ref{sec:fixtau_visstates_wrs} and with the stationary probabilities $\pss{\alpha}$ for state-type events, we find the two lower bounds
\begin{align}
  \eprcgU &\equiv \frac{1}{\tau} \sum_{\alpha,\beta} \pss{\alpha} \propagator{\alpha}{\beta}{\tau} \ln\frac{\propagator{\alpha}{\beta}{\tau}}{\propagator{\beta}{\alpha}{\tau}} \leq \sigma, \label{eq:eprU_cgME} \\
  \eprcgpk &\equiv \sum_{\alpha,\beta} \pss{\alpha} k_{\alpha\beta} \ln\frac{k_{\alpha\beta}}{k_{\alpha\beta}} \leq \sigma \label{eq:eprpk_cgME}
\end{align}
on the EPR of the underlying system proven in App. \ref{app:proof_cgStates_pkUestimators}, which we have specified to observed states in the estimators \eqref{eq:eprcgU} and \eqref{eq:eprpk_cg}, respectively. In addition, we can replace the states in bound \eqref{eq:epr_strobpsi} with coarse-grained state-type Markovian events resulting in the coarse-grained lower bound
\begin{align}
  \eprstrobpsicg(\tau) &\equiv \sum_{\alpha,\beta}\sum_{n=1}^\infty\tau \nu_{\alpha} \wtdPsiAmp{\alpha}{\beta}{n\tau}\ln\frac{\wtdPsiAmp{\alpha}{\beta}{n\tau}}{\wtdPsiAmp{\beta}{\alpha}{n\tau}} \leq \sigma. \label{eq:epr_strobpsi_cg}
\end{align}
This bound results from applying the log-sum inequality to bound \eqref{eq:epr_strobpsi} since, for states $i,j$, we can always replace $\wtdpsiobs{i}{j}{t}$ by $\nu_i\wtdpsiobs{i}{j}{t}$ in the log ratio without changing the estimator. The proof is thus analogous to App. \ref{app:proof_cgStates_pkUestimators}.

The analysis of observations without reference signal leads to inferred WTDs $\wtdpsi{\alpha}{\beta}{t}$, which we would find for a perfect detector that is not subject to dead times. Using $\alpha$ and $\beta$ for any of the coarse-grained Markovian events mentioned above for ease of notation, these WTDs yield the lower bound
\begin{align}
  \eprcgME &\equiv \sum_{\alpha\beta}\frac{f_{\alpha\beta}}{2}\int_0^\infty \nu_\alpha\wtdpsi{\alpha}{\beta}{t}\ln\frac{\nu_\alpha\wtdpsi{\alpha}{\beta}{t}}{\nu_{\tilde{\beta}}\wtdpsi{\tilde{\beta}}{\tilde{\alpha}}{t}} \dd{t} \leq \sigma. \label{eq:eprcgMEbetter}
\end{align}
The factor $f_{\alpha\beta}$ deviates from $1$ if two consecutive transition-type events are never separated by hidden transitions. Then,
\begin{align}
  f_{\alpha\beta} \equiv (1+\chi_{(\alpha,\beta)\in E_\text{st}^2}) \label{def:eprcgMEbetter_factorF}
\end{align}
counts terms of pairs $(\alpha,\beta)$ twice that contain only state-type events, i.e., pairs that are in the set $E_\text{st}^2$. We prove bound \eqref{eq:eprcgMEbetter} in App. \ref{app:proof_cgE_estimator} and conjecture it with the factor \eqref{def:eprcgMEbetter_factorF} in general. It is tighter than the bound \eqref{eq:eprcgME}. Moreover, if we observe only state-type coarse-grained Markovian events, we can use $\wtdnu{\alpha}{\beta}{t} \equiv \nu_\alpha\wtdpsi{\alpha}{\beta}{t}$ instead of the WTDs in the log ratio of the estimator \eqref{eq:eprcgMEbetter}. Using this replacement leaves the estimator unchanged but prevents divergences from occurring in calculations with data obtained from (numerical) experiments.

\subsection{Langevin dynamics}
Overdamped Langevin dynamics can be seen as a limit of discrete Markov networks. Hence, the methods discussed within this paper apply to this type of dynamics as well. For overdamped Langevin dynamics, the entropy estimator \eqref{eq:eprcgME} is a function of the inferable quantitites $\wtdnu{\alpha}{\beta}{t}\equiv \nu_\alpha\wtdpsi{\alpha}{\beta}{t}$. This estimator even looses the factor $1/2$ for nonsingular forces due to a vanishing entropy production during each coarse-grained event \cite{frit26}. This effect stems, for transitions from region to region, from effectively using waiting times between coarse-grained states. It becomes apparent by specifying $\alpha,\beta$ to state-type coarse-grained Markovian events and then rewriting the more general estimator \eqref{eq:eprcgMEbetter} as
\begin{align}
  \eprcgME &= \sum_{\alpha\beta}\int_0^\infty \nu_\alpha\wtdpsi{\alpha}{\beta}{t}\ln\frac{\nu_\alpha\wtdpsi{\alpha}{\beta}{t}}{\nu_{\tilde{\beta}}\wtdpsi{\tilde{\beta}}{\tilde{\alpha}}{t}} \dd{t} \leq \sigma,
\end{align}
where we have used $f_{\alpha\beta}/2 = 1$. We thus also arrive for the special case treated in Ref. \cite{frit26} at the equivalent result for observations that can be interpreted as state-type events. Whereas that result was derived in Ref. \cite{frit26} via expansions in up to leading order in a small parameter $\epsilon$, we rigorously proof the more general estimator \eqref{eq:eprcgMEbetter}.

\section{Distributed dead times} \label{sec:distrdt}
We now assume that dead times are distributed according to a distribution $p(\tau)$. If this distribution is unknown, it can be determined as described in the following subsection.
\subsection{Dead-time distribution of a detector} \label{sec:dtdistribution}
\begin{figure}[H]
  \centering
  \includegraphics[scale=1]{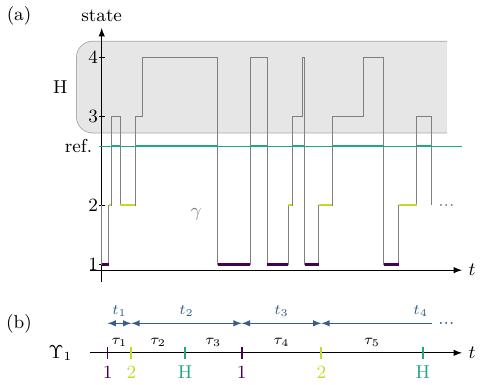}
  \caption{Effect of distributed dead times on recording a trajectory of a Markov network.
    (a) Microscopic trajectory $\gamma$ (gray) of the four-state network in Fig. \ref{fig:simple_model_example}. In Scenario \ref{scen:1}, states $3$ and $4$ are hidden and thus lumped into $H$. The reference signal ``ref.'' (green) renders $H$ noticable. For $\tau = 0$, this signal would lead to observations of states $1,2$ and of ref., which are highlighted with thick colored lines.
    (b) Detection of $\gamma$ as $\Upsilon_1$ in Scenario \ref{scen:1} with a device subject to dead times $\tau_i$ distributed according to $p(\tau)$ and with a reference signal rendering $H$ noticeable. The intervals $t_{l\geq 1}$ are apparent waiting times between the observable states $1$ and $2$.}
  \label{fig:deadtimes_in_traj_distrdt}
\end{figure}

The dead-time distribution $p(\tau)$ of a detector is inferable using a reference signal whenever state-type events, which may be coarse-grained, are detectable. In any such scenario with events $\alpha,\beta,\dots$, a distinctly detectable reference signal renders all dead times measurable as illustrated in Fig. \ref{fig:deadtimes_in_traj_distrdt}. Based on observed trajectory snippets $\snippetO{\alpha}{\beta}{t}$ of length $t$ that start with observing $\alpha$ and end with the successively observed $\beta$, we find the dead-time distribution
\begin{align}
  p(\tau) = \sum_{\alpha,\beta} \pathw{\snippetO{\alpha}{\beta}{\tau}}
\end{align}
as the histogram that accounts for all events detected by the corresponding device, i.e., as the sum over the path weights of all observed snippets detected by the device. Moreover, we get the, potentially effective, propagator elements via
\begin{align}
  \propagator{\alpha}{\beta}{\tau} = \pathw{\snippetO{\alpha}{\beta}{\tau}\vert \alpha} / p(\tau) \label{eq:propagatorElement_ptau}
\end{align}
since the reference signal renders all dead times measurable.

Without the combination of observable state-type events and a reference signal, the distribution $p(\tau)$ of the detectors must be obtained using a different mechanism. If we can effectively measure all dead times $\tau_l$ during an experiment, the propagators and apparent WTDs observed in Sec. \ref{sec:fixdt} result by correcting all observations for $p(\tau_l)$ as for the effective propagator element \eqref{eq:propagatorElement_ptau}. This procedure based on the dead time within a trajectory snippet allows us to even use snippets for which start and end are registered by different detectors that each have a distinct dead-time distribution. We can then use the results in Sec. \ref{sec:fixdt} for thermodynamic inference. In the following sections, we will present additional insights for some of the scenarios.

\subsection{Scenario \ref{scen:1}: A few observable states with reference signal}
An observer in Scenario \ref{scen:1} with distributed dead times $\tau$ is able to determine apparent WTDs $\wtdPsi{i}{j}{t}$ via histograms of waiting times $t_l$ along a trajectory as shown in Fig. \ref{fig:deadtimes_in_traj_distrdt}. These distributions are a generalization of the ones \eqref{def:apparentWTD} introduced in Sec. \ref{sec:fixtau_visstates_wrs}. Their analytical expression
\begin{widetext}
\begin{align}
  \wtdPsi{i}{j}{t} &= \sum_{n=0}^\infty \left[\prod_{l=0}^{n-1} \sum_{i_{l+1}\in H}\int_0^t\dd{\tau_{l}} \propagator{i_l}{i_{l+1}}{\tau_l}p(\tau_l)\right] \int_0^t\dd{\tau_n} \propagator{i_n}{j}{\tau_n}p(\tau_n)\,\delta\!\left[t - \sum_{m=0}^n\tau_m\right], \label{def:apparentWTD_ptau}
\end{align}
\end{widetext}
with $i_0 = i$, the hidden states $i_{l+1}$ and the $\delta$-distribution $\delta[.]$, can be obtained from $p(\tau)$ and the propagator \eqref{eq:propagator} in theory. The distributions \eqref{def:apparentWTD_ptau} lead to the generalized version
\begin{align}
  \eprstrobpsi &\equiv \sum_{i,j}\int_0^\infty \dd{t} \nu_i \wtdPsi{i}{j}{t}\ln\frac{\wtdPsi{i}{j}{t}}{\wtdPsi{j}{i}{t}} \leq \sigma \label{eq:epr_distrtaupsi}
\end{align}
of the lower bound \eqref{eq:epr_strobpsi} on the EPR of the underlying network proven in App. \ref{app:proof_deadtimewtd_based_estimator}.

\subsection{Scenario \ref{scen:3}: A few observable Markovian events}
We now assume Scenario \ref{scen:3} with a detector subject to a dead-time distribtion $p(\tau)$ and an observer being able to determine dead times. In this case, we can infer lower bounds on the mean entropy production $\mean{\Delta s\vert\snippet{\mei}{\mej}{t}}$ resulting from all microscopic trajectories $\snippet{\mei}{\mej}{t}$ that start with an observable Markovian event $\mei$ and end with the next, $\mej$, after time $t$, which a perfect detector would register as coarse-grained trajectories $\snippeto{\mei}{\mej}{t}$. Finding the WTDs $\wtdpsi{\mei}{\mej}{t} = \pathw{\Gamma_{\mei\to \mej}(t)\vert\mei}$ and the rates $\nu_{\mei}$ as in Sec. \ref{sec:fixtau_ME} yields this lower bound \cite{degu24,maie25}
\begin{align}
  \Delta S_{\mei\to \mej}(t) = \ln\frac{ P(\mei)\pathw{\Gamma_{\mei\to \mej}(t)\vert\mei}}{P(\mej)\pathw{\Gamma_{\tilde{\mej}\to\tilde{\mei}}(t)\vert \tilde{\mej}}} \leq \mean{\Delta s\vert \snippet{\mei}{\mej}{t}} \label{def:DeltaS_ME}
\end{align}
in which we use $\nu_{\mei}/\nu_{\mej} = P(\mei)/P(\mej)$.

\section{Concluding perspective} \label{sec:conclpersp}
\begin{table*}
  \centering
  \caption{Lower bounds on the entropy production rate of the underlying Markov network for measurements subject to different cases of dead times in Scenarios \ref{scen:0} to \ref{scen:4}, wherein all states, a few states, a few transitions, a few Markovian events and a few coarse-grained Markovian events, respectively, are, in principle, observable.}
  \label{tab:conclusion_table}
  \begin{tabular}{ccccccc}
    \toprule
    \multicolumn{2}{c}{Dead times} & Scenario \ref{scen:0} & Scenario \ref{scen:1} & Scenario \ref{scen:2} & Scenario \ref{scen:3} & Scenario \ref{scen:4} \\ \midrule
    \multirow{3}{*}{\begin{tabular}{c}fixed, \\ $p(\tau) = \delta(\tau - \tau_0)$\end{tabular} } & with reference signal/ stroboscope & \multirow{6}{*}{\begin{tabular}{c}{\tiny\vspace*{-0.15cm} } \\ full \\ information \\ inferrable, \\ \eqref{eq:epr_ness}\end{tabular}} & \eqref{eq:eprcgU}, \eqref{eq:eprpk_cg}, \eqref{eq:epr_strobpsi} & N/A & \eqref{eq:eprcgU}, \eqref{eq:eprpk_cg}, \eqref{eq:epr_strobpsi} & \eqref{eq:eprU_cgME}, \eqref{eq:eprpk_cgME}, \eqref{eq:epr_strobpsi_cg} \\ \cmidrule[0.5\cmidrulewidth]{2-2}\cmidrule[0.5\cmidrulewidth]{4-7}
                                       & \multirow{2}{*}{without reference signal} & & \multirow{2}{*}{\eqref{def:estimator_WTD_states}} & \eqref{def:estimator_WTD_trans}, \eqref{def:TUR}, & \multirow{2}{*}{\eqref{def:estimator_WTD_ME}, \eqref{def:TUR}} & \multirow{2}{*}{\eqref{eq:eprcgMEbetter}} \\
                                       & & & & \eqref{eq:eprpk_trans_partial}, \eqref{eq:eprU_trans_partial} & & \\ \cmidrule{1-2}\cmidrule{4-7}
    \multirow{3}{*}{\begin{tabular}{c}distributed, \\ arbitrary $p(\tau)$\end{tabular} } & with reference signal & & \eqref{eq:eprcgU}, \eqref{eq:eprpk_cg}, \eqref{eq:epr_distrtaupsi} & N/A & \eqref{eq:eprcgU}, \eqref{eq:eprpk_cg}, \eqref{eq:epr_distrtaupsi} & \eqref{eq:eprU_cgME}, \eqref{eq:eprpk_cgME}, \eqref{eq:epr_strobpsi_cg} \\ \cmidrule[0.5\cmidrulewidth]{2-2}\cmidrule[0.5\cmidrulewidth]{4-7}
    & \multirow{2}{*}{with inferable dead time} & & \multirow{2}{*}{\eqref{def:estimator_WTD_states}} & \eqref{def:estimator_WTD_trans}, \eqref{def:TUR}, & \multirow{2}{*}{\eqref{def:estimator_WTD_ME}, \eqref{def:TUR}} &  \multirow{2}{*}{\eqref{eq:eprcgMEbetter}} \\
                                       & & & & \eqref{eq:eprpk_trans_partial}, \eqref{eq:eprU_trans_partial} & & \\ \bottomrule
  \end{tabular}
\end{table*}
We have introduced a strategy for thermodynamic inference based on observations of a Markov network that are subject to dead times. The strategy assumes that complex decay rates and coefficients of an experimentally obtained quantity that is a weighted sum of exponentials can be recovered. In particular, we have discussed five scenarios in which all states, a few states, a few transitions, a few Markovian events, and a few coarse-grained Markovian events, respectively, are, in principle, observable. For each of these scenarios, we have analyzed different cases in which a detector is subject to fixed or to distributed dead times and we use or do not use a reference signal or mechanism making hidden states noticeable or a mechanism allowing us to deduce the dead time for the current observation. Remarkably, the methods presented in this work enable us to infer quantities like waiting-time distributions and lower bounds on the entropy production rate of the underlying system as if the measurement device(s) were not subject to dead times. Table \ref{tab:conclusion_table} presents an overview of which bounds are applicable in the different situations concerning observational scenarios and dead-times.

In addition to introducing a strategy allowing for thermodynamic inference despite observations being subject to dead times, we have proven two new lower bounds on the EPR of the underlying system. The first one \eqref{eq:epr_distrtaupsi} is based on apparent waiting-time distributions that can analytically be constructed from propagator elements and the dead-time distribution. It uses dead times or stroboscopic observations to leverage information about the dynamics in the hidden subnetwork. Whereas determining these WTDs despite knowing propagator elements may seem unnecessary at first, the obtainable estimator apparently makes use of more information about the hidden dynamics than the estimator based on propagator elements. The new type of estimator can therefore lead to tighter bounds on the EPR of the underlying network.

The second new estimator \eqref{eq:eprcgMEbetter} is a modification of an extant one that is based on distributions of waiting times between successively observed coarse-grained Markovian events given a perfect measurement device that is not subject to dead times. This modified lower bound on the EPR of the underlying Markov network is tighter than the extant one if state-type coarse-grained Markovian events are observed and otherwise equivalent. Moreover, the estimator is valid for overdamped Langevin dynamics too, as are the inference strategies discussed above.

The tools discussed in this work provide a promising basis for further research on thermodynamic inference for observations with measurement devices subject to distributed dead times or other measurement imperfections. Relaxing the requirement of a mechanism that makes dead times noticeable and studying underdamped dynamics, where the mapping to a Markov network is more subtle, seem to be particularly appealing.

\section*{Data Availability}
Data sharing is not applicable to this article as the plotted data can be recreated using the given parameters.

\bibliography{references.bib}

\appendix

\section{Proof of the bounds \eqref{eq:eprpk_cgME} and \eqref{eq:eprU_cgME}} \label{app:proof_cgStates_pkUestimators}
We prove inequality \eqref{eq:eprpk_cgME} starting from the EPR \eqref{eq:epr_ness}. Before finding a bound for this expression, we rewrite it in the form of a Kullback-Leibler divergence based on
\begin{align}
  \sum_{ij} \pss{i} k_{ij}\ln\frac{\pss{i}}{\pss{j}} &= \sum_{i} \pss{i} \Gamma_{i}\ln\pss{i} - \sum_{j} \pss{j} \Gamma_{j}\ln\pss{j} = 0
\end{align}
with escape rate $\Gamma_{i} = \sum_{j}k_{ij}$. Introducing state-type coarse-grained Markovian events $\alpha,\beta,\dots$ and, hence, writing $\pss{i} = \pss{\alpha}\pss{i\vert\alpha}$ for states $i$ in coarse-grained event $\alpha$ leads to
\begin{align}
  \sigma &= \sum_{ij} \pssi k_{ij}\ln\frac{k_{ij}}{k_{ji}} \notag = \sum_{ij} \pssi k_{ij}\ln\frac{\pssi k_{ij}}{\pssj k_{ji}} \notag \\
         &= \sum_{\alpha\beta} \pss{\alpha} \sum_{i\in\alpha,j\in\beta} \pss{i|\alpha} k_{ij}\ln\frac{\pss{\alpha}\pss{i|\alpha} k_{ij}}{\pss{\beta}\pss{j|\beta} k_{ji}}. \label{appeq:proof_sigmapkCG_firststep}
\end{align}
This expression has a lower bound by virtue of the log-sum inequality
\begin{align}
  \sum_i a_i\ln(a_i/b_i) \geq a\ln(a/b), \label{appeq:logsum}
\end{align}
for which $a_i,b_i$ are nonnegative with $a = \sum_i a_i$ and $b = \sum_i b_i$. Applying the inequality to \eqref{appeq:proof_sigmapkCG_firststep} leads to
\begin{align}
  \sigma &= \sum_{\alpha\beta} \pss{\alpha} \sum_{i\in\alpha,j\in\beta} \pss{i|\alpha} k_{ij}\ln\frac{\pss{\alpha}\pss{i|\alpha} k_{ij}}{\pss{\beta}\pss{j|\beta} k_{ji}} \notag \\
         &\geq \sum_{\alpha\beta} \pss{\alpha} \sum_{i\in\alpha,j\in\beta} \pss{i|\alpha} k_{ij}\ln\frac{\pss{\alpha}\sum_{i\in\alpha,j\in\beta} \pss{i|\alpha} k_{ij}}{\pss{\beta}\sum_{i\in\alpha,j\in\beta} \pss{j|\beta} k_{ji}} \notag \\
         &= \eprcgpk. \label{appeq:proof_sigmapkCG_ineq}
\end{align}
Next, we use
\begin{align}
  k_{\alpha\beta} = \sum_{\alpha\beta}\pss{i|\alpha}k_{ij} \label{appeq:proof_sigmapkCG_cgrate}
\end{align}
and $\Gamma_{\alpha} = \sum_{\beta}k_{\alpha\beta}$ with the stationarity of occupation probabilities $\pss{i}$ and $\pss{\alpha}$ to find
\begin{align}
  \sum_i \pssi k_{i\beta} = \sum_i\sum_{j\in\beta}\pssj k_{ji} = \pss{\beta} \Gamma_{\beta}
\end{align}
and
\begin{align}
  \sum_\alpha \pss{\alpha}k_{\alpha\beta} = \sum_\alpha\pss{\beta}k_{\beta\alpha} = \pss{\beta}\Gamma_{\beta},
\end{align}
respectively. In addition, we have
\begin{align}
  \sum_{\alpha\beta} \pss{\alpha} k_{\alpha\beta}\ln\frac{\pss{\alpha}}{\pss{\beta}} &= \sum_{\alpha} \pss{\alpha} \Gamma_{\alpha}\ln\pss{\alpha} - \sum_{\beta} \pss{\beta} \Gamma_{\beta}\ln\pss{\beta} = 0. \label{appeq:proof_sigmapkCG_lnpzero}
\end{align}
Rewriting the lower bound \eqref{appeq:proof_sigmapkCG_ineq} using relations \eqref{appeq:proof_sigmapkCG_cgrate} and \eqref{appeq:proof_sigmapkCG_lnpzero} as
\begin{align}
  \eprcgpk &= \sum_{\alpha\beta} \pss{\alpha} k_{\alpha\beta}\ln\frac{\pss{\alpha} k_{\alpha\beta}}{\pss{\beta} k_{\beta\alpha}} = \sum_{\alpha\beta} \pss{\alpha} k_{\alpha\beta}\ln\frac{k_{\alpha\beta}}{k_{\beta\alpha}}
\end{align}
then concludes the proof of inequality \eqref{eq:eprpk_cgME}.

The propagator elements $\propagator{i}{j}{\tau}$ fullfil similar relations as rates $k_{ij}$. The proof of inequality \eqref{eq:eprU_cgME} thus closely follows the one above. For this proof, we start from the lower bound
\begin{align}
  \frac{1}{\tau}\sum_{ij} \pss{i}\propagator{i}{j}{\tau}\ln\frac{\propagator{i}{j}{\tau}}{\propagator{j}{i}{\tau}} \leq \sigma
\end{align}
that can, e.g., be found in Ref. \cite{baue25}. Using it in the first line of Eq. \eqref{appeq:proof_sigmapkCG_firststep} and performing the steps above, proves the estimator \eqref{eq:eprU_cgME},
\begin{align}
  \eprcgU = \frac{1}{\tau}\sum_{\alpha\beta} \pss{\alpha}\propagator{\alpha}{\beta}{\tau}\ln\frac{\propagator{\alpha}{\beta}{\tau}}{\propagator{\beta}{\alpha}{\tau}} \leq \sigma.
\end{align}

\section{Proof of the estimator \eqref{eq:epr_distrtaupsi} for ignored intermediate measurements leading to WTDs} \label{app:proof_deadtimewtd_based_estimator}
Before we prove the lower bound \eqref{eq:epr_distrtaupsi} for Scenario \ref{scen:1} with distributed dead times $\tau$ and reference signal, we discuss an extant result that we use as a basis. We consider a microscopic trajectory $\gamma$ detected as long trajectory $\Gamma$ along which we observe states $\alpha_k \in \{i,j,\dots, H\}$, where hidden states are lumped into $H$, after dead times $\tau_k$. All observations along a trajectory $\Gamma$ are given by its set
\begin{align}
  \obsO = (\{\tau_k\}_{k=1}^M, \{\alpha_k\}_{k=0}^{M}).
\end{align}
The path weight of such an observed trajectory is
\begin{align}
  \pweight{\Gamma(\obsO)} &= \sum_\gamma \pathw{\gamma} \delta_{\obsO(\gamma),\obsO} \prod_{k=1}^M p(\tau_k), \label{appeq:pe_pathweight}
\end{align}
where the $\delta$ selects all path weights of microscopic $\gamma$ that lead to $\Gamma$. The dead-time distribution $p(\tau)$ is independent of observed states. Hence, the path weight of the time-reversed process is
\begin{align}
  \pweight{\widetilde{\Gamma}(\widetilde{\obsO})} &= \sum_\gamma \pathw{\tilde{\gamma}} \delta_{\obsO(\tilde{\gamma}),\widetilde{\obsO}} \prod_{k=1}^M p(\tau_{M+1-k}) \label{appeq:pe_pathweight_tr}
\end{align}
with the tilde marking time reversal. Since detections of microscopic states $i,j,\dots$ are Markovian events, the path weight \eqref{appeq:pe_pathweight} factorizes. Assuming $\Gamma$ to start and to end with such an event, we label the $N+1$ observed Markovian events as $i_l\in\{i,j,\dots\}$. With $m_l$ measurements leading to snippets $\snippeto{i_{l-1}}{i_l}{t_l;\obsOs_l}$ with apparent waiting times $t_l$ between $i_{l-1}$ and $i_l$ and
\begin{align}
  \obsOs_l = \{\tau_q\}_{q=0}^{m_l},
\end{align}
we have
\begin{align}
  \pweight{\Gamma(\obsO)} &= P(i_0) \prod_{l=1}^N \pweight{\snippeto{i_{l-1}}{i_l}{t_l;\obsOs_l}\vert i_{l-1}}.
\end{align}
The time reverse \eqref{appeq:pe_pathweight_tr} factorizes accordingly. Moreover, the conditional path weights in this product are apparent WTDs
\begin{align}
  \wtdPsi{i_{l-1}}{i_l}{t_l;\obsOs_l} \equiv \pweight{\snippeto{i_{l-1}}{i_l}{t_l;\obsOs_l}\vert i_{l-1}}.
\end{align}

A path $\gamma$ is observed as $\Gamma$ with probability $\pweight{\Gamma(\obsO)|\gamma}$. Its time reverse $\tilde{\gamma}$ can be observed as $\tilde{\Gamma}$ with the same probability
\begin{align}
  \pathw{\widetilde{\Gamma}(\widetilde{\obsO})|\tilde{\gamma}} = \pweight{\Gamma(\obsO)|\gamma}
\end{align}
since the dead-time distribution is independent of detected states. This equality also holds for snippets. Therefore, the argument in Ref. \cite{vdm25} ensures that the lower bound \cite{vdm22b}
\begin{align}
  \sum_{i,j,\obsOs} \int_0^\infty \nu_i\wtdPsi{i}{j}{t;\obsOs}\ln\frac{\wtdPsi{i}{j}{t;\obsOs}}{\wtdPsi{j}{i}{t;\tilde{\obsOs}}} \dd{t} \leq \sigma, \label{appeq:epr_XO}
\end{align}
where $\nu_i$ is the mean rate to observe $i$, holds true in this scenario.

We now rewrite the bound \eqref{appeq:epr_XO} to prove inequality \eqref{eq:epr_distrtaupsi}. Following the argument in App. \ref{app:proof_cgStates_pkUestimators}, inequality \eqref{appeq:epr_XO} is equivalent to
\begin{align}
  \sum_{i,j,\obsOs} \int_0^\infty \nu_i\wtdPsi{i}{j}{t;\obsOs}\ln\frac{\nu_i\wtdPsi{i}{j}{t;\obsOs}}{\nu_j\wtdPsi{j}{i}{t;\tilde{\obsOs}}} \dd{t} \leq \sigma. \label{appeq:epr_XO_nu}
\end{align}
Applying the log-sum inequality \eqref{appeq:logsum} to this bound yields
\begin{align}
  \sigma &\geq \sum_{i,j,\obsOs} \int_0^\infty \nu_i\wtdPsi{i}{j}{t;\obsOs}\ln\frac{\nu_i\wtdPsi{i}{j}{t;\obsOs}}{\nu_j\wtdPsi{j}{i}{t;\tilde{\obsOs}}} \dd{t} \notag \\
         &\geq \sum_{i,j,\obsOs} \int_0^\infty \nu_i\wtdPsi{i}{j}{t;\obsOs}\ln\frac{\sum_{\obsOs}\nu_i\wtdPsi{i}{j}{t;\obsOs}}{\sum_{\obsOs}\nu_j\wtdPsi{j}{i}{t;\tilde{\obsOs}}} \dd{t} \notag \\
         &= \sum_{i,j} \int_0^\infty \nu_i\wtdPsi{i}{j}{t}\ln\frac{\nu_i\wtdPsi{i}{j}{t}}{\nu_j\wtdPsi{j}{i}{t}} \dd{t}
           = \eprstrobpsi,
\end{align}
where $\wtdPsi{i}{j}{t} \equiv \sum_{\obsOs}\wtdPsi{i}{j}{t;\obsOs}$ are the apparent WTDs \eqref{def:apparentWTD_ptau}. This concludes the proof of the lower bound \eqref{eq:epr_distrtaupsi}.

\section{Proof of the lower bound \eqref{eq:eprcgMEbetter} on the EPR for coarse-grained Markovian events} \label{app:proof_cgE_estimator}
We consider systems similar to those discussed for the proof in App. \ref{app:proof_deadtimewtd_based_estimator}. In particular, we focus on systems in which Markovian events $\mathcal{I},\mathcal{J},\dots$, i.e., events that determine the state of the system such that the next state is independent of the dynamics before the event, are accessible in a potentially coarse-grained form. These coarse-grained events $\alpha,\beta,\dots$ each consist of a set of Markovian events that cannot be discerned in observations.

The following proof of the lower bound \eqref{eq:eprcgMEbetter} makes use of WTDs \eqref{def:wtd_ME} and \eqref{def:wtd_cgME}. We will also rely on the estimator \eqref{def:estimator_WTD_ME}, which has been derived in Ref. \cite{vdm22b}. As an additional preparation, we introduce the two conditional probabilities
\begin{align}
  p_{\mathcal{I}\to \mathcal{J}} &= \int_0^\infty \wtdpsi{\mathcal{I}}{\mathcal{J}}{t} \dd{t}
\end{align}
and
\begin{align}
  p_{\alpha\to \beta} &= \int_0^\infty \wtdpsi{\alpha}{\beta}{t} \dd{t}.
\end{align}
Moreover, we define the two quantities
\begin{align}
  \eprcgMEhelper{1} &\equiv \sum_{\alpha,\beta} \int_0^\infty \nu_\alpha \wtdpsi{\alpha}{\beta}{t} \ln\frac{\wtdpsi{\alpha}{\beta}{t}}{\wtdpsi{\tilde{\beta}}{\tilde{\alpha}}{t}} \dd{t},
\end{align}
which has the form of the estimator \eqref{def:estimator_WTD_ME}, and
\begin{align}
  \eprcgMEhelper{2} &\equiv \sum_{\alpha,\beta} \nu_\alpha p_{\alpha \to \beta} \ln\frac{\nu_\alpha}{\nu_{\tilde{\beta}}} = \sum_\alpha \nu_\alpha \ln\frac{\nu_\alpha}{\nu_{\tilde{\alpha}}}, \label{appeq:proof_cgME_helper2}
\end{align}
wherein the last equality follows from $\sum_\alpha \nu_\alpha p_{\alpha\to\beta} = \nu_\beta$ and reordering terms of the sum.

As a first step towards proving inequality \eqref{eq:eprcgMEbetter}, we follow the idea of a partly similar proof in the more specific scenario of a few observable coarse-grained transitions in Ref. \cite{erte24} to find an upper bound on the sum
\begin{align}
  \eprcgMEhelper{1} + \eprcgMEhelper{2} &= \sum_{\alpha,\beta} \int_0^\infty \nu_\alpha \wtdpsi{\alpha}{\beta}{t} \ln\frac{\nu_\alpha\wtdpsi{\alpha}{\beta}{t}}{\nu_{\tilde{\beta}}\wtdpsi{\tilde{\beta}}{\tilde{\alpha}}{t}} \dd{t} \notag \\
                                            &\leq \sum_{\alpha,\beta} \sum_{\substack{\mei\in\alpha \\ \mej\in\beta}} \int_0^\infty \nu_{\mei} \wtdpsi{\mei}{\mej}{t} \ln\frac{\nu_{\mei}\wtdpsi{\mei}{\mej}{t}}{\nu_{\tilde{\mej}}\wtdpsi{\tilde{\mej}}{\tilde{\mei}}{t}} \dd{t} \notag \\
                                            &\leq \sum_{\mei,\mej} \int_0^\infty \nu_{\mei} \wtdpsi{\mei}{\mej}{t} \ln\frac{\nu_{\mei}\wtdpsi{\mei}{\mej}{t}}{\nu_{\tilde{\mej}}\wtdpsi{\tilde{\mej}}{\tilde{\mei}}{t}} \dd{t}. \label{appeq:proof_cgME_interm1a}
\end{align}
Using the definition \eqref{def:wtd_cgME} and the log-sum inequality \eqref{appeq:logsum} yields the first inequality. For the second inequality, we add the terms for trajectory snippets $\mei \to \mej$ that start and end with Markovian events that would lead to a coarse-grained observation with $\alpha = \tilde{\beta}$ and $\beta = \tilde{\alpha}$.

The final upper bound of the inequalities \eqref{appeq:proof_cgME_interm1a} can be split into three terms, one with a log ratio of rates $\nu_\mei$ and two with log ratio of WTDs. Defining $\mathcal{S}$ as the set of Markovian events $\mathcal{I},\mathcal{J},\dots$ that are states allows us to split the sum without the log ratio of rates $\nu_I$ into
\begin{align}
  \eprMEhelper{1} &\equiv \sum_{\mei,\mej} \chi_{(\mei,\mej)\notin\mathcal{S}^2} \int_0^\infty \nu_{\mei} \wtdpsi{\mei}{\mej}{t} \ln\frac{\wtdpsi{\mei}{\mej}{t}}{\wtdpsi{\tilde{\mej}}{\tilde{\mei}}{t}} \dd{t} \label{appeq:proof_cgME_me1}
\end{align}
and
\begin{align}
  \eprMEhelper{2} &\equiv \sum_{r,s} \chi_{(r,s)\in\mathcal{S}^2} \int_0^\infty \nu_{r} \wtdpsi{r}{s}{t} \ln\frac{\wtdpsi{r}{s}{t}}{\wtdpsi{\tilde{s}}{\tilde{r}}{t}} \dd{t}, \label{appeq:proof_cgME_me2}
\end{align}
where $\chi_{.}$ is the characteristic function and $r$ and $s$ are state-type Markovian events. We use the tilde for time-reversed observations of states here to have the same notation for all occurrences of Markovian events. The special choice of waiting times that are measured between leaving a state and entering the next one in the main text allows us to omit the tilde there.

The remaining third term in the final upper bound of the inequalities \eqref{appeq:proof_cgME_interm1a} is
\begin{align}
  \eprMEhelper{3} & \equiv \sum_{\mei,\mej} \nu_{\mei}p_{\mei \to \mej}\ln\frac{\nu_{\mei}}{\nu_{\tilde{\mej}}} = \sum_{\mei} \nu_{\mei}\ln\frac{\nu_{\mei}}{\nu_{\tilde{\mei}}}, \label{appeq:proof_cgME_me3}
\end{align}
where the equality follows with the same argument as in definition \eqref{appeq:proof_cgME_helper2}. Using the three quantities \eqref{appeq:proof_cgME_me1} to \eqref{appeq:proof_cgME_me3}, the inequality \eqref{appeq:proof_cgME_interm1a} takes the form
\begin{align}
  \eprcgMEhelper{1} + \eprcgMEhelper{2} &\leq \eprMEhelper{1} + \eprMEhelper{2} + \eprMEhelper{3}. \label{appeq:proof_cgME_interm1}
\end{align}

We will now bound the terms on the right-hand side of inequality \eqref{appeq:proof_cgME_interm1}. Using $\sigma - \eprMEhelper{3} \geq 0$ yields a proof of the inequality \eqref{eq:eprcgME}. For a sharper version, we bound $\sigma - \eprMEhelper{3}$, the difference between $\sigma$ and the mean EPR of visible transition-type Markovian events, from below as follows. We use inequality \eqref{def:DeltaS_ME} for cases in which transition-type events cannot follow each other in the sequence of observed events, where we have
\begin{align}
  \sigma - \eprMEhelper{3} &\geq \sum_{r,s} \chi_{(r,s)\in\mathcal{S}^2} \int_0^\infty \nu_{r} \wtdpsi{r}{s}{t} \ln\frac{\nu_r\wtdpsi{r}{s}{t}}{\nu_{\tilde{s}}\wtdpsi{\tilde{s}}{\tilde{r}}{t}} \dd{t} \notag \\
                                 &\equiv \eprMEhelper{4}. \label{appeq:proof_cgME_interm2}
\end{align}
Contributions to $\sigma$ involving visible transitions are not part of $\eprMEhelper{4}$. The inequality
\begin{align}
  \sigma \geq \eprMEhelper{1} + \eprMEhelper{2} \label{appeq:proof_cgME_interm3}
\end{align}
follows from the bound \eqref{def:estimator_WTD_ME} with the definitions \eqref{appeq:proof_cgME_me1} and \eqref{appeq:proof_cgME_me2}. Isolating $\eprMEhelper{3}$ in inequality \eqref{appeq:proof_cgME_interm2} and inserting \eqref{appeq:proof_cgME_interm2} and \eqref{appeq:proof_cgME_interm3} into \eqref{appeq:proof_cgME_interm1} leads to
\begin{align}
  \eprcgMEhelper{1} + \eprcgMEhelper{2} &\leq \eprMEhelper{1} + \eprMEhelper{2} + \eprMEhelper{3} \notag \\
                                            &\leq 2\sigma - \eprMEhelper{4}. \label{appeq:proof_cgME_interm4}
\end{align}

For the final step of the proof, we use the set $\Xi$ of state-type coarse-grained events to define the lower bound
\begin{align}
  \eprcgMEhelper{3} \equiv \sum_{\alpha,\beta\in\Xi} \int_0^\infty \nu_\alpha \wtdpsi{\alpha}{\beta}{t} \ln\frac{\nu_\alpha\wtdpsi{\alpha}{\beta}{t}}{\nu_{\tilde{\beta}}\wtdpsi{\tilde{\beta}}{\tilde{\alpha}}{t}} \dd{t} \leq \eprMEhelper{4},
\end{align}
which can be derived analogously to App. \ref{app:proof_cgStates_pkUestimators} from $\eprMEhelper{4}$. Inserting this bound into the intermediate result \eqref{appeq:proof_cgME_interm4} yields the final result
\begin{align}
  \eprcgME = (\eprcgMEhelper{1} + \eprcgMEhelper{2} + \eprcgMEhelper{3})/2 \leq \sigma.
\end{align}
Its equivalence to the estimator \eqref{eq:eprcgMEbetter} becomes apparent upon rewriting with the factor \eqref{def:eprcgMEbetter_factorF}. This proof can be extended to the general case where transition-type events are allowed to follow each other with hidden transitions in between. This extension relies on inequality \eqref{appeq:proof_cgME_interm2}, which we conjecture to hold in this case too.

\end{document}